\documentclass[12pt]{article}
\usepackage{sbc-template}
\usepackage{graphicx,url}
\usepackage[utf8]{inputenc}
\usepackage[english]{babel}

\usepackage[T1]{fontenc}
\usepackage{amsmath}
\usepackage{booktabs}
\usepackage{caption}

\usepackage{comment} 
\usepackage[autostyle,portuguese=brazilian]{csquotes} 
\usepackage{float} 
\usepackage{lipsum} 
\usepackage{outlines} 
\usepackage{tabularx} 
\usepackage{listings} 
\usepackage{xcolor} 
\usepackage{dcolumn} 
\usepackage{units}
\usepackage{tikz} 
\usetikzlibrary{arrows.meta, positioning, fit, shapes.geometric, backgrounds}

\colorlet{numb}{blue!80!black}

\lstdefinelanguage{json}{
    numbers=left,
    stepnumber=1,
    numbersep=4pt,
    showstringspaces=false,
    breaklines=true,
    string=[s]{"}{"},
    comment=[l]{...},
    morekeywords={true,false,null},
    keywordstyle=\color{magenta!80!black}\bfseries,
    stringstyle=\color{green!65!black},
    commentstyle=\color{black!40}\itshape,
    literate=
        *{0}{{{\color{numb}0}}}{1}
         {1}{{{\color{numb}1}}}{1}
         {2}{{{\color{numb}2}}}{1}
         {3}{{{\color{numb}3}}}{1}
         {4}{{{\color{numb}4}}}{1}
         {5}{{{\color{numb}5}}}{1}
         {6}{{{\color{numb}6}}}{1}
         {7}{{{\color{numb}7}}}{1}
         {8}{{{\color{numb}8}}}{1}
         {9}{{{\color{numb}9}}}{1}
}

\title{A Security Monitoring and Analysis Architecture for IoT}

\author{Bernardo B. Zomer\inst{1}, Avelino F. Zorzo\inst{1}}

\address{Pontifical Catholic University of Rio Grande do Sul - PUCRS\\
  \email{bernardo.zomer@edu.pucrs.br, avelino.zorzo@pucrs.br}
}

\begin{document}
\maketitle

\begin{abstract}

This work proposes a software architecture for cybersecurity monitoring and analysis of Internet of Things (IoT) systems. Alongside the architectural design, we developed a Python reference implementation to validate the proposed model. Moniots, as it was named, enables greater visibility and control over security in IoT networks by facilitating vulnerability detection. The architecture aggregates alert sources; in this implementation, the following were used: NVD, ExploitDB, ZAP, and two custom-built sources for detecting insecure services and weak credential use. The program's development was guided by the OWASP IoT Top 10 2018.

\end{abstract}

\section{Introduction}
\label{sec:introduction}

In recent years, the Internet of Things (IoT) has transformed the way we live and work, impacting everything from homes and production lines to healthcare institutions and entire cities. The trend is for current islands of automation to become increasingly interconnected through device connectivity and process automation, providing convenience and efficiency \cite{Greengard_2021}. However, the advancement of IoT brings new challenges, especially regarding the security of the data these systems collect and process. Several IoT use cases rely on sensitive information, such as sleep and heart rate monitors that share medical data with healthcare providers \cite{Figliola_2020}. In industrial environments, IoT can ensure the proper functioning of a production line \cite{Sisinni_2018}; however, this requires access to trade secrets.

Beyond privacy-related challenges, IoT devices, such as sensors, are also susceptible to physical harm when used maliciously. Due to the high connectivity of these systems, they are particularly susceptible to chain attacks, underscoring the need to ensure their security \cite{Schiller_2022}. Although the IoT market is growing rapidly, the IoT security market is still in its infancy \cite{Schiller_2022}. This is due in part to challenges inherent in IoT, such as weak default credentials, low physical security, and the extreme resource constraints of certain devices \cite{Noor_2019}. Against this backdrop, this work proposes Moniots (from Monitoring for IoT Security), a software architecture designed to enhance visibility and control over security in IoT networks. The architecture aims to facilitate the detection of cybersecurity vulnerabilities through a modular and extensible approach. To validate the design, a reference implementation of Moniots was also developed in Python. Although several solutions already exist in the market, there is still room for new offerings that meet its emerging demands \cite{Schiller_2022}. In the following sections, the essential theoretical definitions are addressed (Section \ref{sec:theory}), followed by related work (Section \ref{sec:related}), the architectural design and its implementation (Section \ref{sec:project}), tool validation through empirical tests and coverage analysis (Section \ref{sec:validation}), and final considerations (Section \ref{sec:final}).

\section{Theoretical background}
\label{sec:theory}

To establish the theoretical foundation of this work, this section addresses network scanning (Section \ref{sec:theory:subsec:scan}), the classification of weaknesses and vulnerabilities (Section \ref{sec:theory:subsec:cve}), and the main security risks in IoT (Section \ref{sec:theory:subsec:owasp}).

\subsection{Network scanning}
\label{sec:theory:subsec:scan}

The first step in conducting a network attack is information gathering, and the quality of this collection significantly influences the attack's probability of success \cite{Liao_2020}. Network scanning is the process by which key information about the network is collected --- information such as active devices and ports, running services and operating systems and their versions, etc. \cite{Orebaugh_201, Neu2018, Neu2019}. Nmap \cite{Nmap_2024} is one of the most widely used tools in this field, offering more scanning types and greater firewall evasion capabilities than its main alternatives \cite{Liao_2020}.

\subsection{Classification of weaknesses and vulnerabilities}
\label{sec:theory:subsec:cve}

The Common Weakness Enumeration (CWE) is a project by the MITRE Corporation, launched in 2006, that catalogues common software and hardware weaknesses that can introduce vulnerabilities in systems. This approach is widely adopted as a standard by governmental, industrial, and academic organizations \cite{cwe}. In turn, the Common Vulnerabilities and Exposures (CVE), another MITRE Corporation program established in 1999, aims to record cybersecurity vulnerabilities and exposures stemming from these weaknesses. Throughout its more than two decades of existence, the CVE has been widely adopted by the information security community as an international standard. Today, alerts are commonly issued with CVE identifiers, and the program is adopted and even funded by the American government \cite{cve}. The risk that a vulnerability will lead to a successful attack varies with its severity. To provide an open standard for categorizing severity and other parameters, the Common Vulnerability Scoring System (CVSS) was introduced in 2005 \cite{cvss_history}. The official American government repository for vulnerabilities, the National Vulnerability Database (NVD), enriches CVE records by following the CVSS \cite{nvd}.

\subsection{Main security risks in IoT}
\label{sec:theory:subsec:owasp}

The Open Worldwide Application Security Project (OWASP) is a non-profit organization dedicated to improving software security. It is primarily recognized for its OWASP Top 10 list, which is regularly updated and represents a broad consensus on the most critical risks for web applications, such as code injection and authentication failures. The organization's goal is for companies to use this document as a guide to produce more secure code \cite{Shinde_2016,OWASP_2024}. In 2014, the OWASP Internet of Things Project was launched to build the OWASP IoT Top 10, a version of the list aimed at the Internet of Things as a whole rather than just web applications. The list was last updated in 2018. It represents the ten primary categories of security weaknesses to avoid when building, deploying, or managing IoT systems. The categories are ranked in descending order of prevalence and urgency, based on the authors' research \cite{OWASP_IoT}.

\section{Related work}
\label{sec:related}

Literature reviews in IoT security highlight a frequent lack of concrete software implementations and note that many proposals adopt holistic approaches that neglect security at the individual device level \cite{Rajmohan_2022}. Furthermore, standardizing scanning methodologies guided by frameworks like the OWASP IoT Top 10 has been recommended to ensure comprehensive analysis \cite{Amro_2020}.

Academic solutions often target specific platforms or security pillars. For instance, RESFIT \cite{Arseni_2021} prioritizes network availability using a Linux-based agent and machine learning, while MMT-IoT \cite{Casola_2019} employs unsupervised learning for intrusion detection via a Contiki agent. Conversely, industry tools like Shodan \cite{Amro_2020, Shodan_2025} and Nessus \cite{B_2024, Grice_2019} provide extensive internet-wide or corporate vulnerability scanning, but as proprietary, commercial products.

Moniots distinguishes itself by offering a free, open-source, and strictly agentless approach. Unlike academic counterparts limited to specific operating systems, it ensures broader compatibility across heterogeneous networks and seeks to address all components of the CIA triad. Although its scanning scope is more limited than that of robust industrial scanners like Shodan or Nessus, Moniots provides a highly accessible and extensible alternative for IoT vulnerability aggregation.

\section{Design and implementation}
\label{sec:project}

This section details the design and development process of the Moniots software architecture, the core focus of this work. The primary goal was to create an accessible, adaptable framework that could easily scan a network for its main cybersecurity vulnerabilities in the context of the Internet of Things. To achieve this goal, the project was divided into phases, from defining the architectural components and their interactions (Section \ref{sec:project:subsec:arch}) through technology selection to implementation (Section \ref{sec:project:subsec:impl}). The development followed iterative prototyping principles, enabling continuous adjustments and refinements throughout the process.

\subsection{Architecture}
\label{sec:project:subsec:arch}

\begin{figure}[hbtp]
\centering
\begin{tikzpicture}[
    font=\sffamily,
    auto,
    node distance=1cm and 1cm,
    >=Latex,
    actor/.style={
        ellipse, 
        draw, 
        fill=gray!10, 
        minimum height=2.5em
    },
    module/.style={
        rectangle, 
        rounded corners, 
        draw, 
        fill=blue!10, 
        minimum width=6.5em,
        minimum height=3em, 
        text centered, 
        text width=6.5em
    },
    action/.style={
        circle,
        inner sep=1pt,
        minimum width=1.5em
    },
    background/.style={
        rectangle,
        fill=black!5,
        inner sep=0.25cm,
        rounded corners,
        draw,
        dashed
    }
]

\node[actor] (user) {User};
\node[module, right=of user] (interaction) {Interaction};
\node[module, right=of interaction] (orchestration) {Orchestration};
\node[module, right=of orchestration] (assessment) {Scanning}; 
\node[module, below=of orchestration] (scan) {Assessment};
\node[module, below=of interaction] (formatting) {Formatting};

\draw[->] (user.east) to  node[action] {1} (interaction.west);
\draw[->] (interaction.east) to node[action] {2} (orchestration.west);
\draw[->] (orchestration.east) to node[action] {3} (assessment.west);
\draw[->] (assessment) to [bend left] node[action] {4} (orchestration);
\draw[->] (orchestration.south) to node[action] {5} (scan.north);
\draw[->] (scan) to [bend left] node[action] {6} (orchestration);
\draw[->] (orchestration) to [bend left] node[action] {7} (interaction);
\draw[->] (interaction.south) to node[action] {8} (formatting.north);
\draw[->] (formatting) to [bend left] node [action] {9} (interaction);
\draw[->] (interaction) to [bend left] node[action] {10} (user.south);

\begin{pgfonlayer}{background}
    \node[background, 
          fit=(interaction) (formatting), 
          label={[font=\sffamily\bfseries]above:Input and output}] {};
\node[background, 
          fit=(orchestration) (assessment) (scan), 
          label={[font=\sffamily\bfseries]above:Processing}] {};
\end{pgfonlayer}

\end{tikzpicture}
\caption{Moniots architecture diagram with execution flow}
\label{fig:arch}
\end{figure}
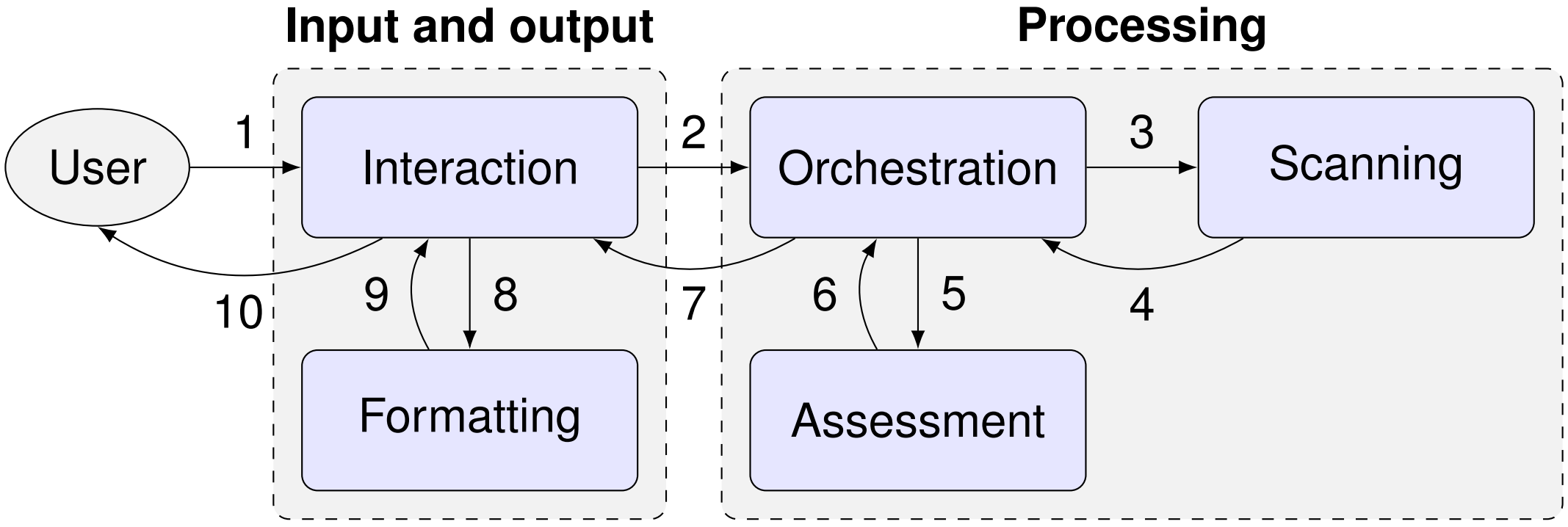

Figure \ref{fig:arch} presents the modules that comprise the Moniots architecture and their relationships within the execution flow. The first is the Interaction module, where the user inputs investigation parameters (1), such as the network range, the minimum severity level for returned alerts, and information required to conduct specific tests, such as Application Programming Interface (API) keys.

Upon receiving the user parameters, the Interaction module sends them to the Orchestration module (2), which initiates the analysis process by scanning the network (3), as described in Section \ref{sec:theory:subsec:scan}. The Scanning component returns the discovered key information in a standardized format (4). This architecture was designed to differ from the holistic approach used by most existing solutions \cite{Rajmohan_2022}. To this end, great importance was placed on the perception layer \cite{Noor_2019} of IoT networks: during Assessment, various submodules sequentially analyze the devices found during the Scanning phase to identify their vulnerabilities (5). It is important to emphasize that these submodules can rely on well-established tools such as the NVD \cite{nvd}. Afterward, the partial results from each submodule are returned to the Orchestration module (6) in a normalized format, then back to Interaction (7). This module forwards the final results to Formatting, where a report in a suitable format for the user's interaction medium is generated (8) and returned (9). The report can then be saved or displayed in some manner (10).

A central pillar of the Moniots architecture is its standardized internal data model. This model serves as a formal contract between modules, defining the exact structure of the data flowing through the workflow --- such as device information and generated alerts. Strict adherence to this data contract enables the architecture to be divided into two decoupled layers: an Input/Output layer (Interaction and Formatting) and a Processing layer (Orchestration, Scanning, and Assessment). Thanks to this separation, one layer can be replaced or extended without impacting the other, making the architecture highly adaptable to different use cases.

This architecture was also designed to be agentless, meaning it does not require dedicated software running on the IoT devices being monitored. While the alternative allows for deeper, more precise investigations, the agentless approach does not require deploying or maintaining such software across the network. This is especially important in the IoT field, where a single network may contain devices with highly heterogeneous architectures.

\begin{figure*}[hbtp]
\centering
\caption{Moniots architecture reference implementation diagram}
\label{fig:impl}
\begin{tikzpicture}[
    font=\sffamily,
    auto,
    node distance=1cm and 1cm,
    >=Latex,
    actor/.style={ellipse, draw, fill=gray!10, minimum height=2.5em},
    module/.style={rectangle, rounded corners, draw, fill=blue!10, minimum width=6.5em, minimum height=3em, text centered, text width=6.5em},
    submodule/.style={rectangle, draw, fill=blue!20, minimum width=5em, minimum height=2em, text centered, font=\small\itshape, rounded corners},
    action/.style={circle, inner sep=1pt, minimum width=1.5em},
    background/.style={rectangle, fill=black!5, inner sep=0.25cm, rounded corners, draw, dashed}
]

\node[actor] (user) {User};
\node[module, right=of user] (interaction) {Interaction \\ \emph{Flask and CLI}};
\node[module, right=of interaction] (orchestration) {Orchestration};
\node[module, right=of orchestration] (assessment) {Scanning \\ \emph{Nmap}};
\node[module, below=of interaction] (formatting) {Formatting \\ \emph{HTML and JSON}};
\node[module, below=of orchestration] (evaluation) {Assessment};
\node[submodule, below=1cm of evaluation] (zap) {ZAP};
\node[submodule, left=0.5cm of zap] (exploitdb) {ExploitDB};
\node[submodule, left=0.5cm of exploitdb] (nvd) {NVD};
\node[submodule, right=0.5cm of zap] (creds) {Creds};
\node[submodule, right=0.5cm of creds] (services) {Services};
\draw[-] (user.east) -- (interaction.west);
\draw[-] (interaction.east) -- (orchestration.west);
\draw[-] (orchestration.east) -- (assessment.west);
\draw[-] (interaction.south) -- (formatting.north);
\draw[-] (orchestration.south) -- (evaluation.north);

\draw[-] (evaluation) -- (nvd);
\draw[-] (evaluation) -- (exploitdb);
\draw[-] (evaluation) -- (zap);
\draw[-] (evaluation) -- (creds);
\draw[-] (evaluation) -- (services);

\end{tikzpicture}
\end{figure*}
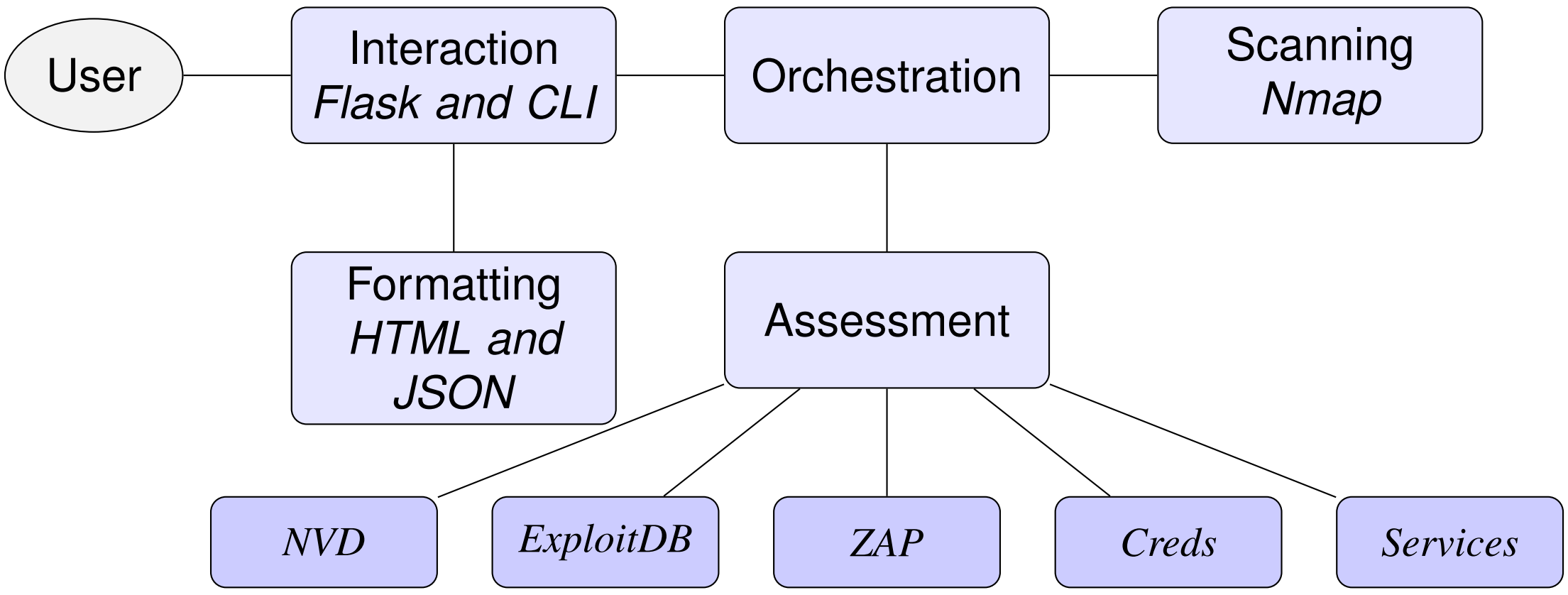

\subsection{Implementation}
\label{sec:project:subsec:impl}

To validate the architecture described in Section \ref{sec:project:subsec:arch}, we developed an application following its design using Python (version 3.12.3) and a set of open-source libraries. The resulting project, along with its dependencies, is open source and available on GitHub at \cite{Zomer_2025}. This section details the primary technologies used and how each architectural component was implemented, while adhering to modularity and separation of concerns. Figure \ref{fig:impl} illustrates how we carried out this implementation. Appendix \ref{appendix} shows some of Moniots screens.

\subsubsection{Interaction and scanning}
\label{sec:project:subsec:impl:subsubsec:inter}

The application offers two execution modes: a command-line interface and a web interface developed with the Flask framework (version 3.1.1). Due to its consolidation as the most popular network scanning tool \cite{Liao_2020}, Nmap was integrated via the python-nmap library (version 0.7.1). During the scan, the tool is executed with parameters to probe open ports for service and version information (\texttt{-sV}), enable operating system detection (\texttt{-O}), and accelerate the scan by assuming a reasonably fast and reliable network (\texttt{-T4}) \cite{Lyon_2009}.

\subsubsection{Assessment and scheduling}
\label{sec:project:subsec:impl:subsubsec:eval}

The core of Moniots' data processing is the assessment module. When applying the architecture, it is important to consider which vulnerability assessment submodules to use, as they provide the primary component of the final report: the alerts. Given the limited development time, prioritizing which alert sources to incorporate was crucial. The selection of alert sources was guided by the OWASP IoT Top 10 list \cite{OWASP_2024}, with the goal of ensuring that the implemented tools covered as many vulnerabilities as possible. Priority was given to those with higher criticality -- that is, those with a lower ranking in the classification. Additionally, it was decided that all included tools should be open access and free of charge. Upon completion of this analysis, five alert sources were selected:

\begin{outline}
    \1 NVD, as mentioned in Section \ref{sec:theory:subsec:cve}, is the U.S. government's official vulnerability database and enriches CVE records with criticality data (CVSS). It was included due to its notoriety and the vulnerability prioritization capability it offers.
    \1 ExploitDB is a public database that archives exploits and proofs of concept for known vulnerabilities. Its inclusion is strategic, as the existence of an exploit for a CVE increases the associated risk, indicating that the flaw is actively exploitable \cite{ExploitDB_2025}. In this implementation, the searchsploit tool must be available on the host system. It queries the database, and the results are then cross-referenced with the NVD to enrich alerts with severity levels.
    \1 \textit{Zed Attack Proxy} (ZAP) is the world's most widely used web application scanner \cite{ZAP_2025}. Originally part of OWASP, it has been maintained by Checkmarx since September 2023 but remains an open-source project aligned with the organization it was formerly part of \cite{ZAP_2025_Ownership}. It was chosen for its ability to detect flaws in web interfaces through both passive and active testing, and it has been widely used by IoT device vendors, including for external network access \cite{Cheng_2021}.
    \1 Moniots Services is a custom-developed submodule that processes the running services data obtained by Nmap and alerts on insecure services, such as FTP and others that transmit sensitive data in plain text \cite{NIST_SP800_53R5}. As part of a hardening strategy, the module also flags exposure of secure services such as SSH on their default ports, aiming to reduce the attack surface for automated scans. This set of rules is expressed in a YAML configuration file, allowing it to be modified without changing the application logic.
    \1 Moniots Creds is another custom-developed alert source that attempts to access discovered devices via brute force through SSH and HTTP. The credential list used originates from Mirai \cite{Gamblin_2017}, a botnet that exploits poorly protected IoT devices to launch large-scale cyberattacks \cite{Krebs_2017}; however, because it is a CSV configuration file, it can be easily modified, as with the previous submodule. If access is obtained, this submodule terminates the session without damaging the device and generates an alert.
\end{outline}

Because most assessment submodules perform I/O-bound operations, we implemented their execution scheduling using a thread-pool-based parallelism strategy. This approach involves creating a queue where each item represents applying a submodule to a specific device. A set of worker threads -- in a number exceeding the processing cores to maximize throughput during I/O wait periods -- consumes tasks from the queue concurrently. This model eliminates synchronization bottlenecks and optimizes resource utilization.

It is worth noting that, during execution, the output from the aforementioned tools is continuously standardized to the data model presented in Section \ref{sec:project:subsec:arch} before being passed to other modules. Once all items have been processed, these results are returned to the interaction module.

\subsubsection{Formatting}
\label{sec:project:subsec:impl:subsubsec:format}

Two formatting modules were developed. The first outputs findings in JSON format for consumption by external tools, while the second generates interactive HTML reports using Jinja templates. These reports consolidate device information, open ports, operating system matches, and a filterable list of security alerts.

\section{Validation}
\label{sec:validation}

To demonstrate the effectiveness and applicability of the Moniots architecture, this section details the validation process of the reference implementation. The objective of the validation is twofold: first, to conduct a functional validation, demonstrating that the tool is capable of identifying vulnerabilities within a controlled environment (Section \ref{sec:validation:subsec:tests}); second, to perform a coverage validation, analyzing how the tool's capabilities align with the security risks highlighted by the OWASP IoT Top 10 (Section \ref{sec:theory:subsec:owasp}).

\subsection{Empirical testing}
\label{sec:validation:subsec:tests}

Functional validation was conducted in a test environment using a Raspberry Pi 4 Model B, intentionally configured insecurely to assess the implementation's capabilities and limits. The planned demonstration for the event will replicate this exact setup in real time, requiring only a standard laptop and the aforementioned Raspberry Pi. Additionally, a video explaining the tool's installation and functionality is available at \url{https://youtu.be/OVX1NrI9_pE}. The following scenarios detail the results.

\begin{description}
    \item[Scenario 1: Credential verification] To validate the Moniots Creds submodule, a web server was configured on the target with a login form at the \texttt{/login} endpoint. Moniots generated the expected "Critical" alert for the \texttt{admin:admin} credentials. However, when moving the form to \texttt{/admin} or using credentials absent from the list, the flaw went unnoticed. This demonstrates that, although functional, the module's effectiveness depends directly on the comprehensiveness of its configuration.
    \item[Scenario 2: Insecure service detection] With FTP, TFTP, and SSH (port 22) services active on the target, Moniots correctly generated a "Critical" alert for the FTP exposure and a "Medium" alert for SSH, suggesting it be exposed on a different port as a hardening practice. No alert was generated for TFTP, as it was not included in the rules file. The test thus validates the Moniots Services detection engine, while highlighting its reliance on a well-defined knowledge base.
    \item[Scenario 3: Vulnerable component analysis] With the vsftpd v3.0.3 FTP server installed, the ExploitDB submodule correctly identified the denial-of-service exploit ID \texttt{49719} \cite{ExploitDB_2021}, corresponding to a denial-of-service vulnerability in this version. Notably, because this exploit lacks an associated CVE in its ExploitDB entry, the NVD module did not generate an alert, demonstrating how multiple data sources complement each other. At the same time, the lack of a CVE prevented the tool from assigning a severity level to the alert. In such cases, the tool arbitrarily assigns a "Medium" level, potentially leading to an inadequate assessment of the actual risk.
    \item[Scenario 4: Web interface scanning] A web interface on the target was programmed with two flaws: the absence of the \texttt{X-Frame-Options} header, which protects against clickjacking attacks, and a header injection vulnerability, where the content of \texttt{X-Forwarded-For} was reflected in the response without sanitization. The ZAP integration validated the first flaw; however, it did not detect the injection vulnerability, even with its active scanner. The result highlights the limitations of consolidated tools and reinforces the importance of a multi-source approach.
\end{description}

Taken together, the empirical tests confirm that the components of the Moniots reference implementation are functionally capable of detecting the vulnerability classes for which they were designed, while also clarifying the limitations of their respective approaches.

\subsection{Coverage analysis}
\label{sec:validation:subsec:coverage}

The second stage of validation involves analyzing the extent of coverage provided by the Moniots reference implementation for the top 10 IoT security risks \cite{OWASP_IoT}. The following analysis details, for each weakness category, whether the implementation provides coverage and which verification submodules are used.

\begin{outline}[enumerate]
    \1 \textbf{Direct coverage:} Weak passwords (I1) and default settings (I9) are actively tested by Moniots Creds. Insecure network services (I2) are flagged by Moniots Services \cite{NIST_SP800_53R5}. Insecure interfaces (I3) are tested via ZAP. Outdated components (I5) are mapped to CVEs via NVD and ExploitDB.
    \1 \textbf{Indirect or partial coverage:} Insecure data transfer (I7) and insufficient privacy protection (I6) are partially covered by detecting unencrypted protocols via Moniots Services.
    \1 \textbf{Out of scope:} Categories requiring physical access, deep system analysis, or traffic interception---such as lack of secure update mechanisms (I4), lack of device management (I8), and lack of physical hardening (I10)---fall outside the capabilities of an agentless remote scanner.
\end{outline}

The analysis, therefore, demonstrates that the Moniots architecture, through its reference implementation, provides coverage -- whether direct, indirect, or partial -- for seven of the ten risk categories in the OWASP IoT Top 10. The tool focuses on remotely detectable vulnerabilities, which aligns with its purpose as an agentless network scanner.

\section{Conclusion}
\label{sec:final}

The rapid expansion of IoT has introduced critical security challenges, primarily due to device heterogeneity and many manufacturers' neglect of security \cite{Figliola_2020,Schiller_2022}. This work addressed the problem by proposing Moniots, a modular, agentless software architecture that centralizes vulnerability analysis in IoT networks.

The reference implementation successfully aggregated alerts from NVD, ExploitDB, and ZAP, as well as custom modules for insecure services and weak credentials. Empirical testing validated the tool's effectiveness in identifying flaws, providing some coverage for seven out of ten risks in the OWASP IoT Top 10.

As a limitation, the agentless approach restricts deep internal analysis (e.g., verifying firmware updates or data at rest). Future work includes developing an optional agent for hybrid investigations, expanding the credential brute-force logic, and improving data correlation for alerts lacking CVE identifiers. Ultimately, Moniots establishes a functional, open-source foundation for IoT security monitoring.

\bibliographystyle{IEEEtran}
\bibliography{references}

\appendix

\section{Moniots screens}
\label{appendix}

\begin{figure}[H]
    \centering
    \includegraphics[width=0.8\linewidth]{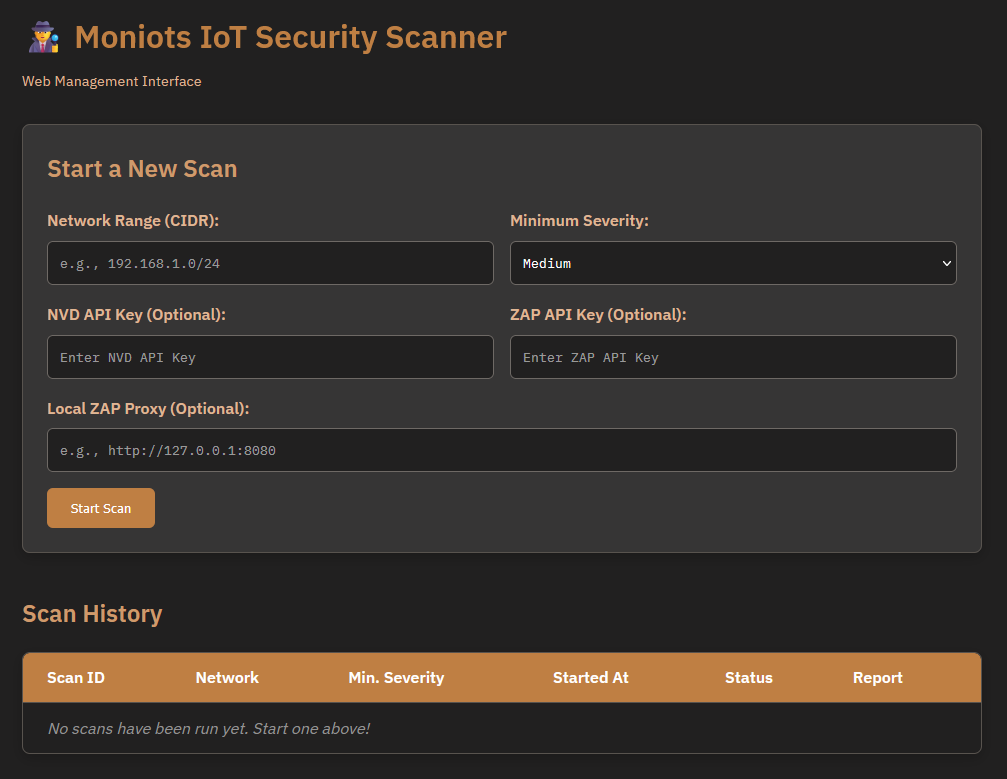} 
    \caption{Moniots main screen}
    \label{fig:alerts}
\end{figure}

\begin{figure}[H]
    \centering
    \includegraphics[width=0.9\linewidth]{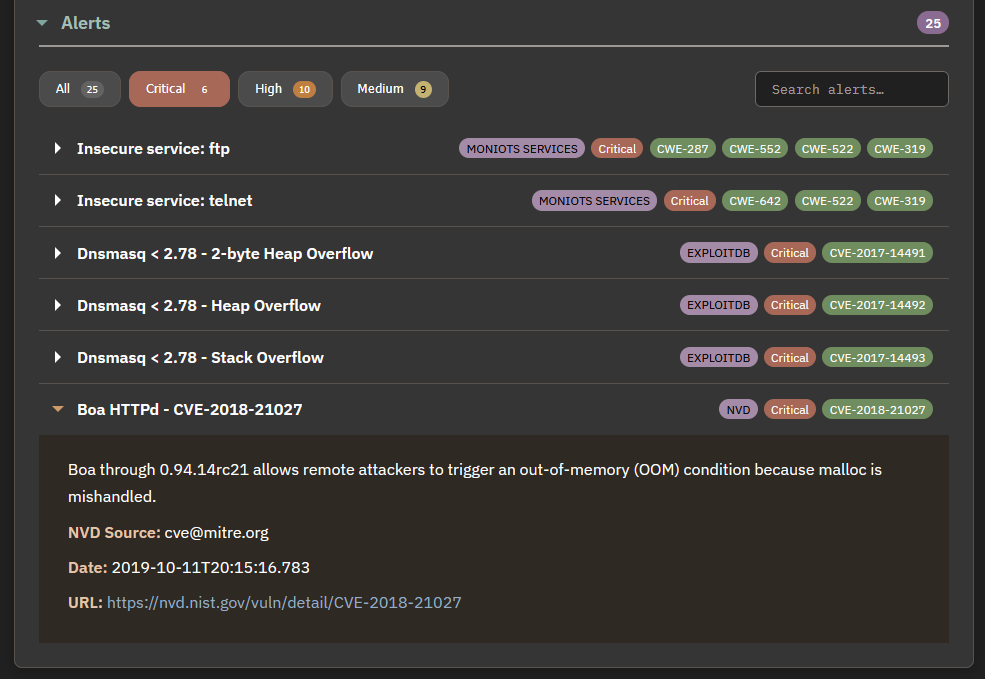} 
    \caption{Moniots report alerts}
    \label{fig:alerts}
\end{figure}

\begin{figure}[H]
    \centering
    \includegraphics[width=0.9\linewidth]{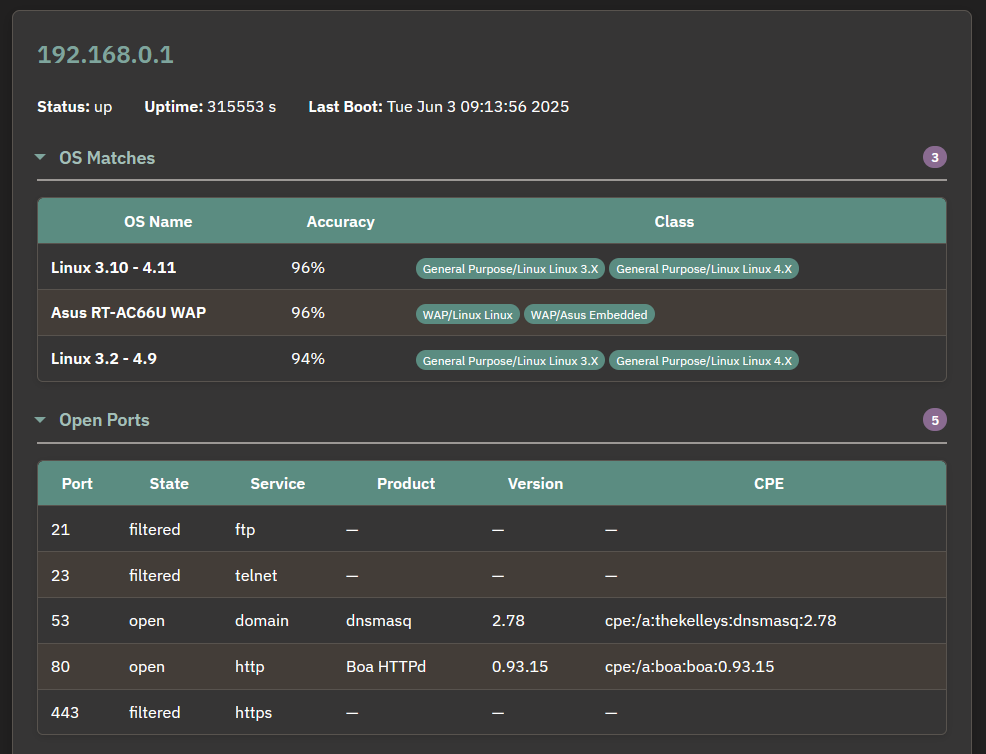} 
    \caption{Moniots ports list}
    \label{fig:devices}
\end{figure}

\begin{figure}[H]
    \centering
    \includegraphics[width=0.9\linewidth]{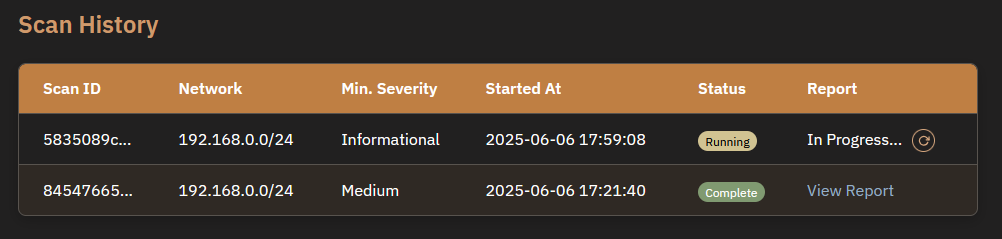} 
    \caption{Moniots queue}
    \label{fig:queue}
\end{figure}

\begin{figure}[H]
    \centering
    \includegraphics[width=0.9\linewidth]{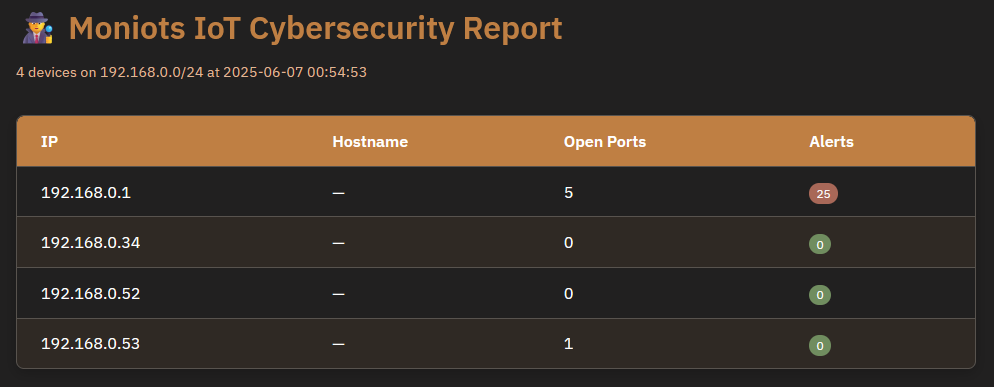} 
    \caption{Moniots devices list}
    \label{fig:devices}
\end{figure}

\end{document}